\documentclass[14pt,a4paper]{extarticle}
\usepackage[T1]{fontenc}

\usepackage{amsmath,amssymb}
\usepackage[a4paper,margin=2.54cm]{geometry}
\usepackage{newtxtext,newtxmath}
\usepackage{graphicx}
\usepackage{booktabs}
\usepackage{array}
\usepackage{float}
\usepackage[font=normalsize,labelfont=bf,labelsep=period,justification=centering]{caption}
\usepackage[numbers,sort&compress]{natbib}
\usepackage{indentfirst}
\setcitestyle{super}
\graphicspath{{figures/}}
\title{\textbf{Bounded Observation and Evidence-Strength Matching in Automated Web Testing}}
\author{Cheng Li, Jiexiong Liu, Yixuan Chen, Ziheng Huang}
\date{}
\begin{document}
\maketitle
\section*{Abstract}
Automated web testing is increasingly delegated to tool-using agents, yet the conclusions produced by existing harnesses are routinely stronger than the evidence that supports them. An action that returns successfully, a page that changes in any way, or an endpoint that answers with a success status is commonly recorded as a pass, even when the expected condition already held before the action, when no expectation was declared at all, or when the observation window simply expired. This paper presents a testing method in which every conclusion is derived from an explicitly bounded observation and is never stronger than the evidence collected within it. The method establishes an isolated headless session over a loopback-only protocol channel, subjects every request to a request-level authorization gate, verifies action preconditions in an isolated execution world, separates causal verification from the observation of terminal states, jointly verifies negative business constraints through rejection, feedback freshness, and declared invariants, and reduces outcomes to six states by a fixed priority. We formalize the decision criteria, analyse the failure modes that each criterion excludes, and discuss the limits of the approach. The resulting procedure produces reports that can be audited step by step.

Keywords: automated web testing; test oracle; evidence strength; bounded observation; negative constraint verification; agent tooling

\section{Introduction}
Web applications are increasingly exercised by tool-using agents rather than by hand-written scripts. Language models that interleave reasoning with action can drive a real browser across many steps, and recent benchmarks evaluate them on shopping, content management, software engineering, and general web tasks\citep{r1,r2,r3,r4,r5,r6,r7,r8,r9}. The connective tissue between an agent and a browser is usually a tool protocol\citep{r10} backed by a general-purpose automation framework\citep{r11,r12,r13} or by a protocol-level channel to the debugging interface of the browser\citep{r14}.

Yet the conclusions these harnesses produce are routinely stronger than the evidence that supports them. Three patterns dominate current practice. An action that returns successfully is recorded as a success. Any change in the page is treated as evidence that the action had its intended effect. A success status from an endpoint is taken as proof that the interface flow works. Each pattern conflates a signal with a proof, and each becomes a defect amplifier once the same signal is aggregated into a pass rate.

The classical statement of the oracle problem asks what a test should check\citep{r15}. In agent-driven testing the problem has a second face: not only what is checked, but how much a check can license. If the expected condition already held before the action, observing it afterwards licenses nothing about the action. If the observation window expired, the observation licenses ``not observed'', not ``failed''. If the policy of the harness itself blocked a request, the failure of the page to change licenses nothing about the product. Because quality models treat a passing test as evidence of conformance\citep{r16}, these distortions propagate from a single step to the whole report.

A second gap concerns negative business constraints. Uniqueness, requiredness, format, range, reference, permission, and state constraints are where business defects concentrate, yet they are usually verified one-sidedly: a harness either checks that the request was rejected or checks that an error message appeared, but rarely both, and almost never together with whether the declared page state remained unchanged. Four misjudgements follow. A stale message that was already on the page is mistaken for a new one. A rejected submission with no visible feedback is recorded as a pass. A submission that a faulty client-side check allowed through, and that the server accepted, is recorded as a pass. A request that the harness itself blocked is recorded as a product defect.

A third gap is authorization. Testing necessarily issues write requests, and negative tests are the most dangerous class because a faulty client-side check can write invalid data into a live system. The HTTP semantics specification is explicit that a safe method is not guaranteed to be free of side effects\citep{r17}, so a harness cannot treat a read-only default as a guarantee. Most harnesses decide write access with a single global flag, which is neither granular nor auditable, and most leave side channels such as event streams and peer connections open.

This paper addresses the three gaps with a single principle: the strength of a conclusion must not exceed the strength of the evidence that supports it. We operationalize the principle as a testing method in which every observation is bounded, every action is verified causally, every negative constraint is verified jointly, and every outcome is reduced by a fixed priority over six states.

The contributions of this paper are as follows. First, we formalize bounded observation and evidence-strength matching as explicit decision criteria, including a causal verification rule that separates ``the action caused the result'' from ``the result was already there''. Second, we describe a request-level authorization gate that turns a declared scope into a per-request decision enforced at two layers, with blocked requests retained as evidence. Third, we introduce a joint verification matrix for negative constraints that combines rejection, feedback freshness, and declared invariants. Fourth, we define an outcome algebra with six states and a fixed reduction priority that keeps timeouts, missing evidence, policy obstruction, and cleanup failures out of the pass and fail buckets. Fifth, we analyse the failure modes that these criteria exclude and discuss the limits of the approach.

The remainder of the paper is organized as follows. Section 2 reviews related work. Section 3 presents the system architecture. Section 4 formalizes the method. Section 5 analyses the failure modes and compares the approach with existing practice. Section 6 discusses limitations, and Section 7 concludes.

\section{Related Work}
\subsection{Browser automation and protocol-level control}
Browser automation has converged on two control surfaces. The first is a driver that speaks a standardized command language to a browser; the WebDriver specification\citep{r18} and its bidirectional successor\citep{r19} define the command vocabulary, and frameworks implement it with their own process and page models. The second is a protocol-level channel to the debugging interface of a browser, of which the Chrome DevTools Protocol is the most widely deployed example\citep{r14}. The two surfaces differ in what they can observe. A driver exposes a curated element model, whereas the protocol exposes request interception, execution contexts, and device emulation directly. Our work uses the protocol surface directly, because request interception and isolated execution contexts are the two primitives on which both the authorization gate and the page probe depend. Protocol-level control also interacts with the platform model: element geometry is obtained from the CSS object model view module\citep{r20}, script evaluation follows the language semantics of the host\citep{r21}, and the document model that a selector addresses is defined by the HTML standard\citep{r22}. Event-driven exploration of graphical interfaces has been studied most intensively on mobile platforms, where comparisons of input generation tools show a large variance in effectiveness\citep{r23} and where automated explorers drive the interface through its event model\citep{r24}.

Framework-level automation carries costs that matter in controlled environments. A framework ships its own runtime, selector engine, and process supervisor, which increases installation size and start-up time, and couples the version of a test suite to the version of the framework. A protocol channel has no such coupling: the only dependency is the browser binary itself. The price is that every safety property must be implemented explicitly, which is precisely the subject of this paper.

\subsection{Agents on the web}
Benchmarks that place agents on the web evaluate end-to-end task success rather than step-level evidence: they measure whether a product was purchased, whether a post was published, and whether a multi-application task was completed. This is the right objective for a benchmark and the wrong objective for a test report, which must answer which requirement was checked, by which observation, and with what strength. Work on agent safety reaches a related conclusion from the opposite direction, showing that agents frequently take actions whose consequences they cannot assess\citep{r25,r26}.

\subsection{Test oracles, adequacy, and flakiness}
The oracle problem is usually framed as the difficulty of deciding whether an observed output is correct\citep{r15}. Adequacy criteria formalize what it means for a test suite to be sufficient\citep{r27}, and mutation testing operationalizes adequacy by seeding faults and measuring detection\citep{r28}. Neither framework addresses the case in which an observation exists but licenses less than the conclusion drawn from it. Flakiness research shows the operational cost of the opposite error: tests that pass and fail non-deterministically undermine confidence in the entire suite\citep{r29,r30}. Our approach reduces flakiness at the source by making the observation window and the failure condition explicit, and by refusing to convert an unobserved state into a failure.

Several families of techniques generate or evaluate test inputs without an explicit oracle: property-based testing checks invariants over generated inputs\citep{r31}, differential testing compares implementations that should agree\citep{r32}, metamorphic testing checks relations between inputs and outputs\citep{r33}, combinatorial testing covers interaction faults\citep{r34}, and model-based testing derives expectations from a model of the system\citep{r35}. Dynamic analysis techniques such as concolic execution and whitebox fuzzing explore paths rather than assert properties\citep{r36,r37}, and large language models are now used to generate test inputs and unit tests directly\citep{r38,r39}. On the web specifically, state recovery makes an Ajax application crawlable\citep{r40} and invariant-based approaches check declared properties automatically\citep{r41}. Debugging methodology in turn emphasises the reproducibility of a failure over the volume of failures reported\citep{r42}, and testing standards formalize what a test case, a test procedure, and a test report are\citep{r43}. Our method is complementary to all of these: it does not generate inputs, but it defines what a generated or declared input may license once executed.

\subsection{Negative and constraint testing}
Security verification standards prescribe negative testing as a category of its own, requiring that rejected inputs be verified together with the feedback they produce\citep{r44,r45}, and the most common web risks are precisely those that arise when a constraint is enforced inconsistently between client and server\citep{r46}. In practice, however, constraint testing is expressed as assertions on a response code and on a message, and the two are usually checked by different mechanisms. The gap we close is the joint interpretation: a rejected request without a new visible feedback is a different defect from a rejected request with feedback, and both differ from a submission that was accepted.

\subsection{Layout and visual judgement}
Visual regression tooling compares screenshots and reports pixel differences, which is useful for catching unintended changes but conflates rendering noise with defects\citep{r47}. Semantic judgement by a vision model is not reproducible, because the same screenshot may receive opposite verdicts under different prompts, and it cannot be traced to a requirement. Accessibility guidelines define what must be perceivable and operable\citep{r48} and how roles and states should be exposed\citep{r49}, which makes declared attributes a sound basis for assertions. Our approach keeps geometry as the measurable quantity, requires that a layout rule be declared with a requirement source, and reports geometric findings as candidates rather than defects.

\subsection{Authorization and least privilege}
Least privilege is a classical principle of protection\citep{r50}, and the web platform encodes it in the origin model\citep{r51} and in content security policy\citep{r52}. Trust decisions on the network are constrained by certificate pinning\citep{r53,r54}, and browser fingerprinting research shows how much a browser reveals about its host even when the user does not intend it\citep{r55}. A testing harness that drives a real browser inherits all of these concerns and adds one of its own: it is the component that decides which requests reach the system under test. We therefore treat the scope of a run as a security property that must hold at the request level, not as a configuration convenience.

\section{System Overview}
The system is a background testing service that exposes a small set of tools over a standard input-output tool protocol. It does not modify the settings of any host, does not attach to a browser that the user is currently running, and does not call any model interface. The business acceptance criteria are supplied by the calling agent or by the user; the service executes, verifies, and retains evidence. Figure 1 shows the architecture.

\begin{figure}[H]
\centering
\includegraphics[width=15.6cm]{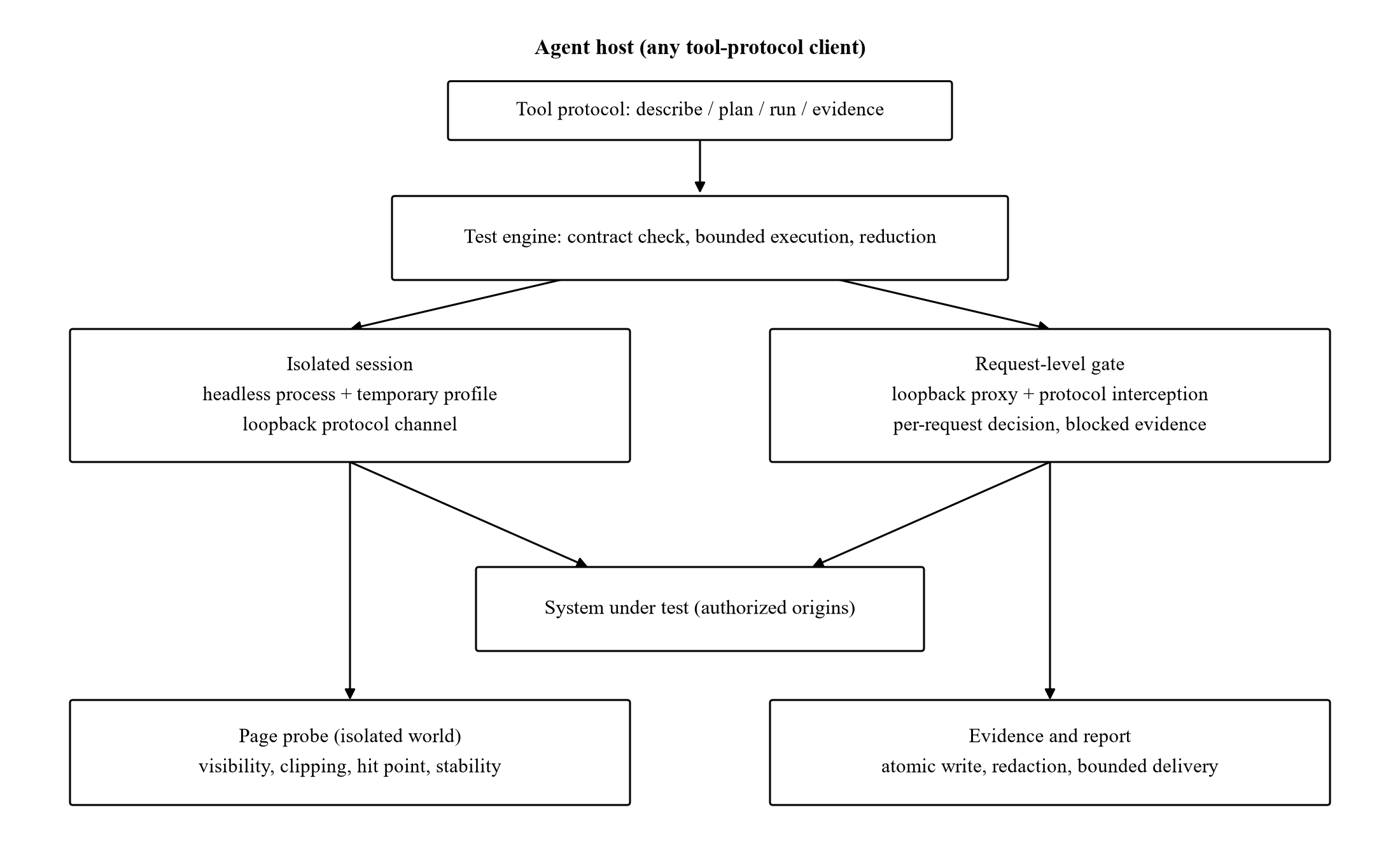}
\caption{System architecture of the background testing service.}
\end{figure}

A run begins with a project configuration that fixes the scope: the base address, the explicitly authorized origins, the write authorization table, the denied path table, the roles, the viewports, the resource budgets, and the evidence policy. The scope is fixed when the service starts and cannot be widened by any tool call. A declarative plan is then submitted and validated against a contract, and the plan is expanded across viewports before any budget is consumed. Only after validation does the engine start an isolated session, execute the plan case by case and viewport by viewport, and reduce the results.

The tool surface is deliberately narrow: describe the scope, observe a page, validate a plan, start a run, query status, read evidence by identifier, replay a case, cancel a run, and purge evidence under explicit confirmation. A service runs one task at a time, and a replay after a restart must use the original plan file.

\section{Method}
\subsection{Isolated session and loopback channel}
The session is an independent headless browser process with a unique temporary user profile. The process is started with a system-assigned debugging port, a proxy pointing at the loopback gate, and a set of flags that disable background networking, component updates, synchronization, extensions, notifications, and quick user datagram protocol traffic. Because the port is assigned by the system, the endpoint is unknown at launch; the module polls a port discovery file inside the temporary profile and accepts it only when the port is an integer in the legal range and the path matches the expected debugging prefix. Before connecting, the endpoint is validated again: the scheme must be the unencrypted socket scheme, the host must be the loopback address, the port must be present, the path must begin with the debugging prefix, and no credentials may appear. Any violation is reported as an obstruction before a connection is attempted.

The channel correlates responses by an incrementing identifier, times every call independently, demultiplexes events by session and method, and rejects all in-flight calls when the connection closes. Remote error messages are summarised rather than forwarded, because they may contain expressions, addresses, or credentials. Cancellation, process exit, and interrupt signals trigger the same shutdown path, which closes the browser, terminates the owned process tree, and removes the temporary profile; both cleanup results enter the outcome reduction.

\subsection{Request-level authorization gate}
The gate has two layers. An egress layer is a forward proxy on the loopback address, and a protocol layer intercepts every request at the request stage. Both layers apply the same decision function, so a request that passes one layer cannot bypass the other. Tunnel requests are allowed only when the target is an exact authorized origin without path, query, or credentials; protocol upgrade requests are always refused; subframe requests are always refused at the protocol layer; and socket connections, transport peer connections, and window opening are disabled before any page script runs. A global request counter bounds the traffic that one run may generate. Figure 2 shows the decision flow.

\begin{figure}[H]
\centering
\includegraphics[width=15.6cm]{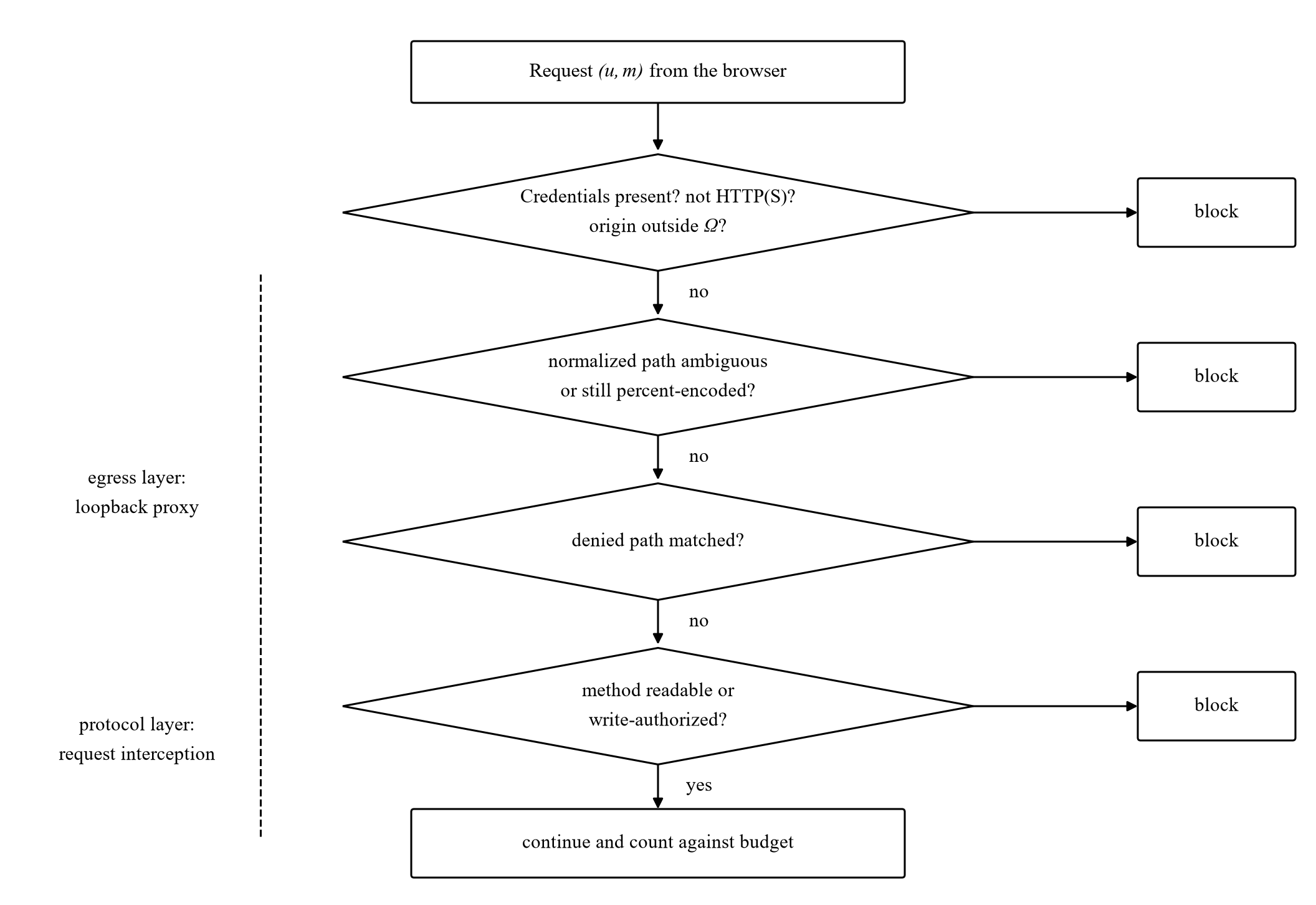}
\caption{Decision flow of the request-level authorization gate.}
\end{figure}

Let the reachable origin set be $\Omega$, built from the origin of the base address and the explicit origin list, as given by Eq. (1).

\begin{equation}
\Omega =\{O(b)\}\cup A
\end{equation}

where $\Omega$ is the reachable origin set, $b$ is the configured base address, $O$(·) is the origin function returning the scheme, host, and port of an address, and $A$ is the explicit origin list, each entry of which must be an exact origin without path, query, or credentials.

For a request address $u$ and a request method $m$, the authorization decision is given by Eq. (2).

\begin{equation}
D(u,m)=I[B(u)]\cdot I[O(u)\in \Omega ]\cdot I[E(p)]\cdot I[m\in R\lor W(m,p)]
\end{equation}

where $D$($u$,$m$) is the authorization decision, one for admitted and zero for blocked; $u$ is the request address; $m$ is the request method; $O$($u$) is the origin of $u$; $p$ is the path of $u$ after percent-decoding and normalization; $B$($u$) is the basic legality indicator, which is one when $u$ carries neither user name nor password and its scheme is the hypertext transfer protocol or its secure variant; $E$($p$) is the path legality indicator, which is one when $p$ contains neither a backslash nor a residual percent-encoding and matches no denied path; $R$ is the readable method set, consisting of GET, HEAD, and OPTIONS; $W$($m$,$p$) is the write authorization predicate; and $I$[·] is the indicator function. The decision fails closed: an exception during evaluation is treated as a block.

The write authorization predicate is given by Eq. (3), where each record of the authorization table consists of a method field and a path pattern field.

\begin{equation}
W(m,p)=I[\exists r\in T:r_{m}=m\land M(r_{\pi },p)]
\end{equation}

where $T$ is the write authorization table, $r$ is a record of $T$, $r$\textsubscript{m} is the method field of that record, $r$\textsubscript{$\pi$} is the path pattern field, and $M$(·,·) is the path matching function.

The path matching function is given by Eq. (4).

\begin{equation}
M(\pi ,p)=I[p=\pi ]\lor I[\text{endsWith} (\pi ,*)\land \text{startsWith} (p,\pi _{0})]
\end{equation}

where $\pi$ is the path pattern, $p$ is the normalized request path, $\pi$\textsubscript{0} is the prefix obtained by removing the trailing asterisk from $\pi$, and endsWith(·,·) and startsWith(·,·) are the suffix and prefix predicates. Prefix matching must be declared explicitly with a trailing asterisk, which prevents the common mistake of authorizing a parent path and thereby opening every child path. Normalization precedes matching, so an ambiguous encoding is rejected before any pattern is consulted.

Certificate trust is verified before the session starts. For every secure origin in $\Omega$, an independent connection checks host name matching and validity period; when a fingerprint is configured, the certificate digest is compared with it, and the digest of the public key information is exported as a browser start-up parameter so that the browser trusts only that key. No global option for ignoring certificate errors is offered.

\subsection{Plan contract and budget folding}
The plan is declarative. Structural validation covers the version, the title, the uniqueness of case identifiers, the legality of step and assertion kinds, the non-emptiness of selectors and paths, numeric ranges, and the completeness of mandatory fields. Semantic validation covers the existence and uniqueness of roles and viewports, the reachability of navigation targets, the relation between a terminal wait and the run budget, the authorization of interface steps and negative steps, and the authorization of the environment variables a step refers to. A negative step must be authorized even when the declared rejection mode is client-side interception, because a faulty client-side check may submit anyway.

Budget folding expands every case over its declared viewport set before any budget is consumed, and the expanded counts are compared with the case limit and the step limit. Validation also emits warnings that do not block execution but enter the report: a case whose basis is inferred can never pass, layout checks should cover more than two widths, the default timeout outcome of a terminal wait is inconclusive, and a negative step without declared invariants cannot claim that the page state was unchanged.

\subsection{Preconditions for action dispatch}
The page probe is serialized as a whole and evaluated in a newly created isolated execution world, so that overrides of common built-in objects by the page under test cannot change the behaviour of the probe and no probe state survives between calls. A page target is created in a paused state and is resumed only after request interception, script injection, and viewport configuration are in place, which guarantees that the policy is installed before any page script runs. For a target element $e$, effective visibility is given by Eq. (5).

\begin{equation}
V(e)=C(e)\cdot I[| F(e)| >0]\cdot \prod_{a\in \text{Anc} (e)} v(a)
\end{equation}

where $V$($e$) is the effective visibility indicator of element $e$, $C$($e$) is the connectivity indicator that is one while $e$ still belongs to the current document, $F$($e$) is the set of client fragment rectangles of $e$, Anc($e$) is the ancestor chain obtained by walking up from $e$, and $v$($a$) is the visibility factor of ancestor $a$.

The visibility factor of an ancestor is given by Eq. (6).

\begin{equation}
v(a)=I[\text{disp} (a)\neq \text{none} \land \text{vis} (a)\notin H\land \text{op} (a)\neq 0\land \text{cv} (a)\neq \text{hidden} ]
\end{equation}

where disp($a$) is the display mode of ancestor $a$, vis($a$) is its visibility property, op($a$) is its opacity, cv($a$) is its content visibility property, $H$ is the set of hiding values whose members are hidden and collapse, and none and hidden are the corresponding values. The factor is one only when all four conditions hold.

Whether an element lies inside the viewport and whether it is clipped by a scrolling container is described by the clipped rectangle. Let the original rectangle of fragment $f$ be ($x$\textsubscript{f}, $y$\textsubscript{f}, $w$\textsubscript{f}, $h$\textsubscript{f}), let the viewport width be $W$\textsubscript{v}, let $A$\textsubscript{c} be the set of clipping ancestors, and let the padding box of a member be ($x$\textsubscript{a}, $y$\textsubscript{a}, $w$\textsubscript{a}, $h$\textsubscript{a}). Horizontal clipping is given by Eq. (7); the vertical case is analogous.

\begin{equation}
[x_{c}^{-},x_{c}^{+}]=[x_{f},x_{f}+w_{f}]\cap [0,W_{v}]\cap \bigcap_{a\in A_{c}} [x_{a},x_{a}+w_{a}]
\end{equation}

where $x$\textsubscript{c}\textsuperscript{-} and $x$\textsubscript{c}\textsuperscript{+} are the left and right boundaries of the clipped rectangle, $x$\textsubscript{f} and $w$\textsubscript{f} are the left boundary and width of the original fragment rectangle, $W$\textsubscript{v} is the current viewport width, $A$\textsubscript{c} is the set of ancestors whose horizontal or vertical overflow mode is hidden, clip, scroll, or auto, $x$\textsubscript{a} and $w$\textsubscript{a} are the left boundary and width of the padding box of ancestor $a$, $\cap$ denotes interval intersection, and $\bigcap$ denotes intersection over all members of a set. The width of the clipped rectangle is the larger of the difference between $x$\textsubscript{c}\textsuperscript{+} and $x$\textsubscript{c}\textsuperscript{-} and zero, so a negative size cannot occur. When a fragment is clipped by nested scrolling containers, the layered intersection yields the part that is genuinely visible rather than an approximation by the viewport boundary, which matters most for action controls inside tables.

On top of visibility and clipping, the dispatch precondition is given by Eq. (8).

\begin{equation}
P(e)=V(e)\land \neg X(e)\land S(e)\land T(e)
\end{equation}

where $P$($e$) is the dispatch precondition indicator of element $e$, $V$($e$) is given by Eq. (5), $X$($e$) is the disabled indicator that is one when $e$ matches the disabled pseudo-class or lies inside an inert or accessibility-disabled subtree, $S$($e$) is the geometric stability indicator that is one when the position and size of $e$ change by at most half a pixel between two consecutive frame callbacks, and $T$($e$) is the hit indicator given by Eq. (9).

The hit indicator is given by Eq. (9).

\begin{equation}
T(e)=I[\exists f\in F(e):\text{hit} (c(f))\in \{e\}\cup \text{Desc} (e)]
\end{equation}

where $F$($e$) is the set of client fragment rectangles of $e$, $c$($f$) is the clipped rectangle of fragment $f$ obtained from Eq. (7), hit(·) is the hit test function returning the topmost element at a point, and Desc($e$) is the set of descendants of $e$. Equation (9) requires that some fragment has a clipped centre whose hit element is $e$ itself or one of its descendants, that is, the element is neither clipped nor covered.

If Eq. (8) holds before dispatch, the hit point is resolved once more immediately before the event is dispatched; a deviation of more than half a pixel terminates the step as an obstruction, which prevents an overlay introduced by a hover handler from being forced through. Key and text input are dispatched as raw key events and text insertion events rather than assigned through script, so that listeners and controlled components receive an input sequence consistent with real input. A password field accepts only values supplied through an environment variable; a literal plan value is refused.

\subsection{Bounded observation and causal verification}
For every action step, the baseline indicator of the expected condition is read before the action, and the completion state, the failure state, and the policy obstruction indicator are sampled at a fixed interval inside a bounded window after it. Let $b$\textsubscript{k} be the baseline indicator of the $k$-th action step and $n$\textsubscript{k} the number of explicit assertions verified inside the window. The verified and unverified indicators are given by Eq. (10).

\begin{equation}
v_{k}=(1-b_{k})\cdot I[n_{k}\geq 1],\quad q_{k}=1-v_{k}
\end{equation}

where $v$\textsubscript{k} is the verified indicator of the $k$-th action step, $q$\textsubscript{k} is its unverified indicator, $b$\textsubscript{k} is the baseline indicator that is one when the expected condition already held before the action, $n$\textsubscript{k} is the number of explicit assertions verified after the action, and $I$[·] is the indicator function. Equation (10) states that whenever the expected condition held before the action, a subsequent pass proves nothing about the action and the step is recorded as unverified, and that an action without a declared expectation proves only that the action was issued. Figure 3 shows the timeline.

\begin{figure}[H]
\centering
\includegraphics[width=15.6cm]{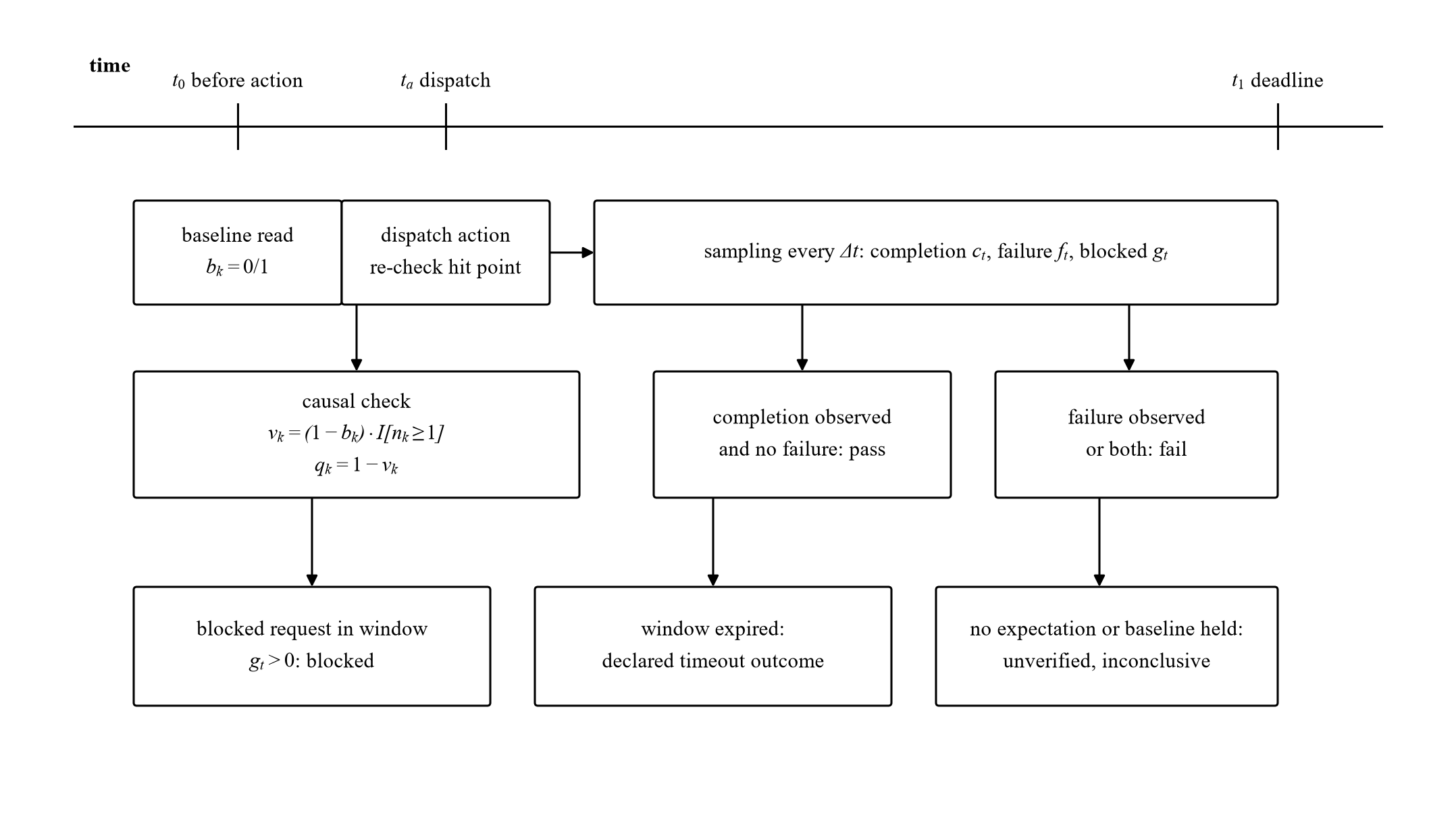}
\caption{Bounded observation window and causal verification.}
\end{figure}

The pass condition of a case is given by Eq. (11).

\begin{equation}
\Gamma (c)=I[\sum_{k} n_{k}\geq 1]\cdot I[\sum_{k} q_{k}=0]\cdot I[\kappa (c)\neq \text{inferred} ]\cdot I[\beta (c)=0]\cdot I[\epsilon (c)=0]
\end{equation}

where $\Gamma$($c$) is the pass indicator of case $c$, the summation runs over all steps of the case, $\kappa$($c$) is the basis type of the case, taking confirmed, inferred, or regression, $\beta$($c$) is the number of policy obstructions observed inside the case, and $\epsilon$($c$) is the number of page script exceptions observed inside the case. The five conjuncts correspond to five exclusions: without any assertion there is nothing to decide, an unverified action leaves the evidence chain incomplete, an inferred basis means the acceptance rule itself is unconfirmed, a policy obstruction means the request never reached the system under test, and a script exception means the page state is not trustworthy.

The window decision is given by Eq. (12), where sampling runs between the dispatch instant $t$\textsubscript{a} and the deadline $t$\textsubscript{1}.

\begin{equation}
\Theta _{w}=\begin{cases}\text{blocked} , &  \exists t\in [t_{a},t_{1}]:g_{t}>0 \\ \text{failed} , &  \exists t\in [t_{a},t_{1}]:f_{t}=1 \\ \text{passed} , &  \exists t\in [t_{a},t_{1}]:c_{t}=1\land f_{t}=0 \\ \tau _{w}, &  \text{otherwise} \end{cases}
\end{equation}

where $\Theta$\textsubscript{w} is the outcome of the window, $t$ is the sampling instant, $g$\textsubscript{t} is the number of policy obstructions observed up to $t$, $f$\textsubscript{t} is the failure state indicator at $t$, $c$\textsubscript{t} is the completion state indicator at $t$, and $\tau$\textsubscript{w} is the declared timeout outcome, which is inconclusive or failed and defaults to inconclusive. Equation (12) gives the highest priority to policy obstruction, because in that case the absence of change is caused by the harness itself, and gives the failure state priority over the completion state, because when both hold at the same sampling instant only the stricter conclusion is defensible.

\subsection{Joint verification of negative constraints}
A negative step declares a constraint kind, a click target, the exact path and method of the potential request, a rejection mode, a feedback selector with the expected text, and an optional set of invariants. Before the click is dispatched the module performs three preparations: it authorizes the potential request, it verifies that every invariant holds before the action, and it starts a feedback observer that records the number of matching elements as a baseline. After dispatch it observes requests and feedback simultaneously. Figure 4 shows the flow.

\begin{figure}[H]
\centering
\includegraphics[width=15.6cm]{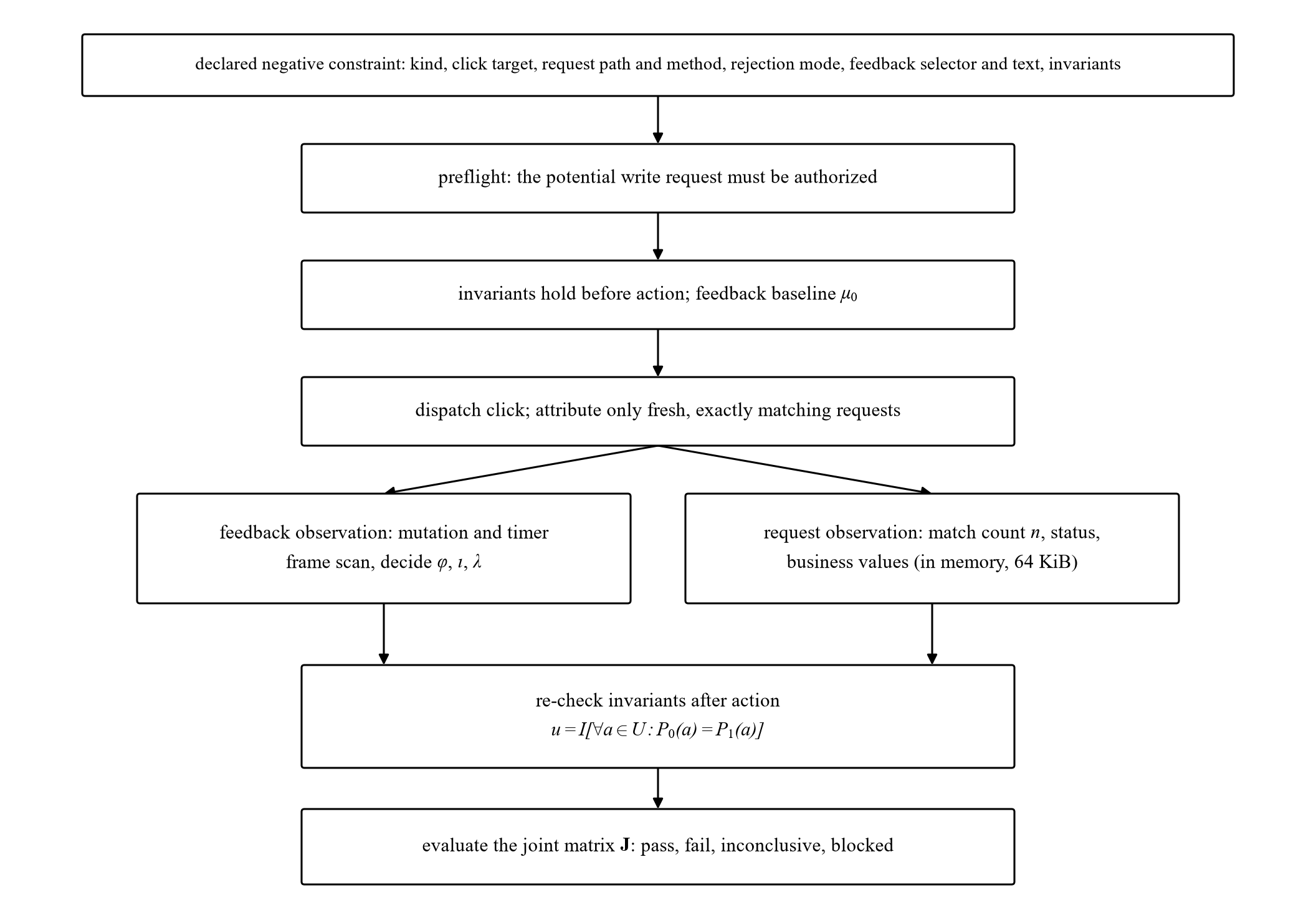}
\caption{Joint verification of a negative business constraint.}
\end{figure}

Feedback freshness, preexisting feedback, and the limitation indicator are given by Eq. (13).

\begin{equation}
\phi =I[\exists t\in [t_{a},t_{1}]:\mu _{t}>\mu _{t-1}],\quad\iota =I[\mu _{0}>0],\quad\lambda =I[\exists j:L_{j}>B_{j}]
\end{equation}

where $\phi$ is the freshness indicator, $\mu$\textsubscript{t} is the number of elements that are visible and contain the expected text at the $t$-th sample, $\mu$\textsubscript{0} is the number of matching elements found by the baseline scan before dispatch, $\iota$ is the preexisting indicator, $\lambda$ is the limitation indicator, \textbf{\textit{L}} is the scan load vector whose components are the number of elements hit in one scan, the number of text nodes, the number of characters in one element, the duration of one scan in milliseconds, and the number of fragments that contain the expected text but are only partially visible, \textbf{\textit{B}} is the budget vector whose components are fifty, two thousand, two thousand, fifty, and zero, and $j$ is the component index. Only an increase in the number of matching elements counts as new feedback, so a stale message that is merely re-created as a node is not mistaken for a response to the current action; a scan that exceeds its budget or that cannot determine visibility marks the observation as limited, and a limited sample never enters a confirmed conclusion.

Request attribution is given by Eq. (14) and counts only requests that begin after the action is armed.

\begin{equation}
n=\sum_{j} I[\text{origin} (u_{j})=\text{origin} (b)\land \text{path} (u_{j})=\pi _{r}\land m_{j}=m_{r}\land t_{j}\geq t_{a}]
\end{equation}

where $n$ is the number of matching requests, $u$\textsubscript{j}, $m$\textsubscript{j}, and $t$\textsubscript{j} are the address, method, and start instant of the $j$-th request, $b$ is the base address, $\pi$\textsubscript{r} and $m$\textsubscript{r} are the exact path and method declared by the step, and $t$\textsubscript{a} is the instant at which the action is armed. Origin, path, and method must all match exactly and the request must begin after arming, so concurrent requests, existing polling, and redirect chains are not attributed to the action. Business value checks on a response body are performed in memory only, bounded by sixty-four kibibytes, and no response body is persisted.

The invariance decision is given by Eq. (15).

\begin{equation}
u=I[\forall a\in U:P_{0}(a)=P_{1}(a)]
\end{equation}

where $u$ is the invariance indicator, $U$ is the set of invariants declared by the step, and $P$\textsubscript{0}($a$) and $P$\textsubscript{1}($a$) are the values of predicate $a$ before and after the action. When $U$ is non-empty and some predicate changes, the step fails; when $U$ is empty the check is not performed and the report records that fact, so no claim of an unchanged page state is made. An invariance check verifies only the declared page conditions and never proves that a database was left untouched.

The joint outcome is taken from the matrix given by Eq. (16), whose rows are rejection results and whose columns are feedback states.

\begin{equation}
\boldsymbol{J} =\begin{bmatrix}\text{passed}  & \text{inconclusive}  & \text{failed}  \\ \text{failed}  & \text{failed}  & \text{failed}  \\ \text{inconclusive}  & \text{inconclusive}  & \text{inconclusive}  \\ \text{blocked}  & \text{blocked}  & \text{blocked} \end{bmatrix}
\end{equation}

where \textbf{\textit{J}} is the joint outcome matrix whose four rows correspond, from top to bottom, to a rejection that is established, not established, ambiguous, and undecidable, and whose three columns correspond, from left to right, to fresh, preexisting, and missing feedback. An established rejection with fresh feedback passes; an established rejection with preexisting feedback is inconclusive, because nothing proves that the current action produced a new message; an established rejection with missing feedback fails, which is exactly the missing error message that should be reported; a rejection that is not established always fails, including a duplicate submission that was accepted and a business code that does not match; an ambiguous rejection is inconclusive, for example when several matching requests cannot be attributed; and an undecidable rejection is blocked, for example when the response exceeds the observation limit or the request does not finish inside the window. When the invariance decision detects a change, the step fails regardless of the matrix entry.

\subsection{Layout candidates}
Layout inspection runs after the page is ready and populated, and covers desktop, intermediate, breakpoint neighbours, and mobile widths. Before scanning, the layout is allowed to settle: the viewport size, the document scroll size, and the rectangles of key elements are sampled repeatedly inside a bounded interval, and the layout is considered settled when the sample stops changing for one hundred and fifty milliseconds and fonts have finished loading. An unsettled layout is marked incomplete and enters the limitation list.

Declared rules are evaluated by Eq. (17), where a same-row rule compares vertical centres and a non-overlap rule compares the two overlap extents.

\begin{equation}
\delta =| y_{a}+h_{a}/2-y_{b}-h_{b}/2| ,\quad(\omega ,\eta )=\text{size} (R_{a}\cap R_{b})
\end{equation}

where $\delta$ is the vertical centre difference of the two elements, $\omega$ and $\eta$ are the horizontal and vertical overlap extents, $R$\textsubscript{a} and $R$\textsubscript{b} are the rectangles of the two elements whose top-left coordinates and sizes are denoted ($x$\textsubscript{a},$y$\textsubscript{a},$w$\textsubscript{a},$h$\textsubscript{a}) and ($x$\textsubscript{b},$y$\textsubscript{b},$w$\textsubscript{b},$h$\textsubscript{b}), size(·) is the function returning the width and height of a rectangle, and $\cap$ denotes rectangle intersection. A same-row rule is recorded as a mismatch when $\delta$ exceeds the tolerance, and a non-overlap rule is recorded as a mismatch when both $\omega$ and $\eta$ exceed the tolerance, which defaults to eight pixels. When a rule declares a width interval and the current viewport width falls outside it, the rule is recorded as outside the breakpoint and counts neither as a match nor as a mismatch. Each selector must match exactly one visible element; absence or ambiguity is reported as an obstruction.

Besides declared rules, the scan produces candidates for horizontal overflow, viewport overflow of fixed elements and dialogs, occlusion of a visible control at its centre, horizontal clipping of a table action, a collapsed table cell whose text still paints outside it, and overlap of visible text fragments from different elements. An overlapping pair is discarded when an opaque cover lies above it, where opacity requires a background alpha and a product of ancestor opacities of at least zero point nine nine, so transparent hover layers and ellipsis are not mistaken for overlapping text. Figure 5 illustrates the geometric relations. Every finding is recorded as a candidate with the target rectangle, the related rectangle, the actual viewport, and the scroll offset, so that it can be reviewed against a screenshot.

\begin{figure}[H]
\centering
\includegraphics[width=15.6cm]{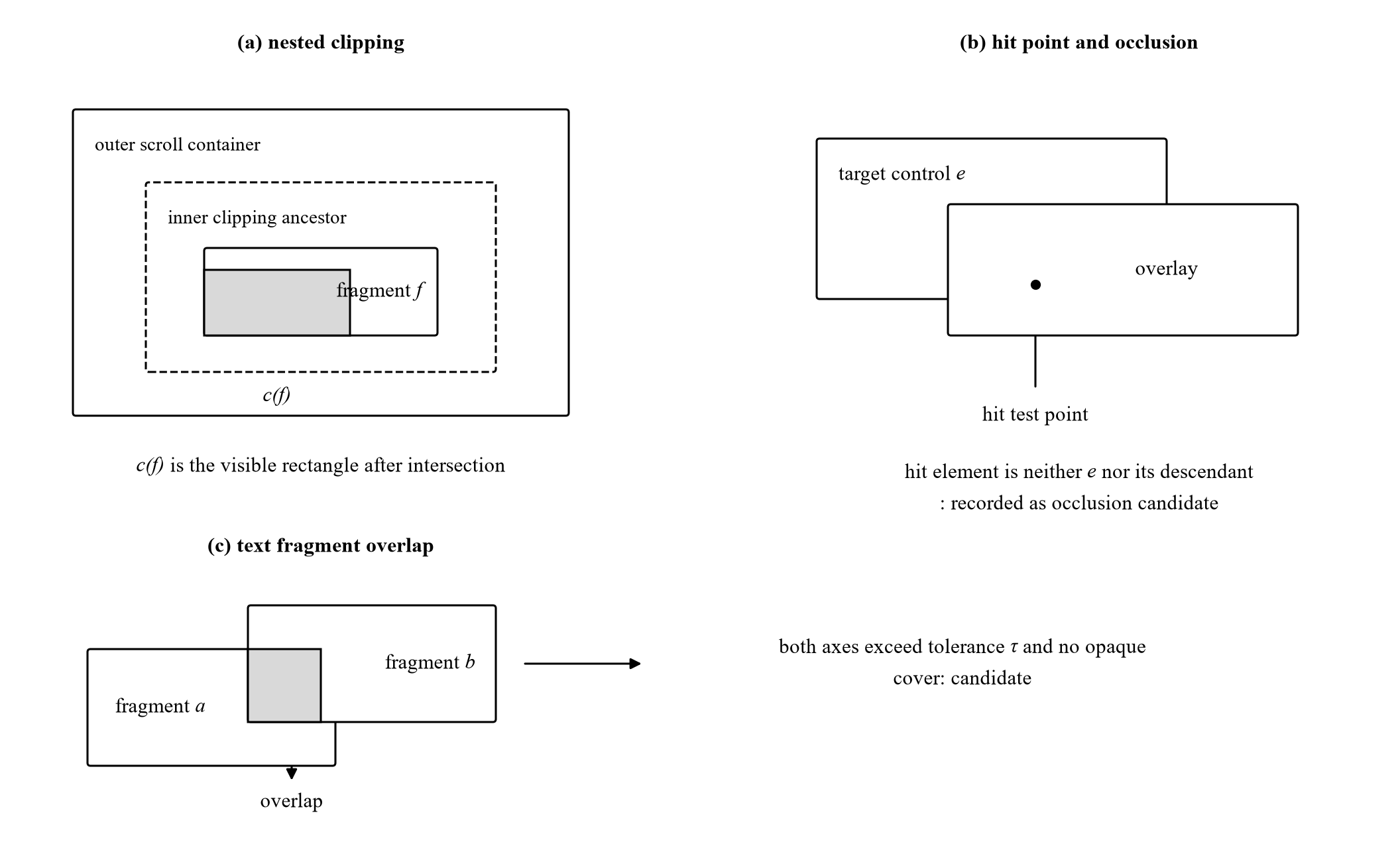}
\caption{Geometric candidate discovery: nested clipping, occlusion, and text overlap.}
\end{figure}

\subsection{Outcome reduction and evidence handling}
Outcomes are reduced by a fixed priority. Let the outcome set be $S$ and let the priority sequence be ($s$\textsubscript{1},$s$\textsubscript{2},$s$\textsubscript{3},$s$\textsubscript{4},$s$\textsubscript{5}), corresponding to failed, cancelled, blocked, inconclusive, and skipped. The reduction is given by Eq. (18).

\begin{equation}
\Theta (S)=\begin{cases}s_{j}, &  j=\text{min} \{i:s_{i}\in S\} \\ \text{passed} , &  S\neq \emptyset \land S\cap \{s_{1},s_{2},s_{3},s_{4},s_{5}\}=\emptyset  \\ \text{inconclusive} , &  S=\emptyset \end{cases}
\end{equation}

where $\Theta$($S$) is the reduced outcome, $S$ is the set of outcomes that participate in the reduction, $s$\textsubscript{1} to $s$\textsubscript{5} are failed, cancelled, blocked, inconclusive, and skipped, and $j$ is the index of the highest priority state present in $S$. Any state present decides the outcome, so a passing step cannot mask a failing one; a pass requires a non-empty set that contains none of the five states; and an empty set, which means that nothing decidable was observed, is inconclusive. Figure 6 shows the priority relation.

\begin{figure}[H]
\centering
\includegraphics[width=15.6cm]{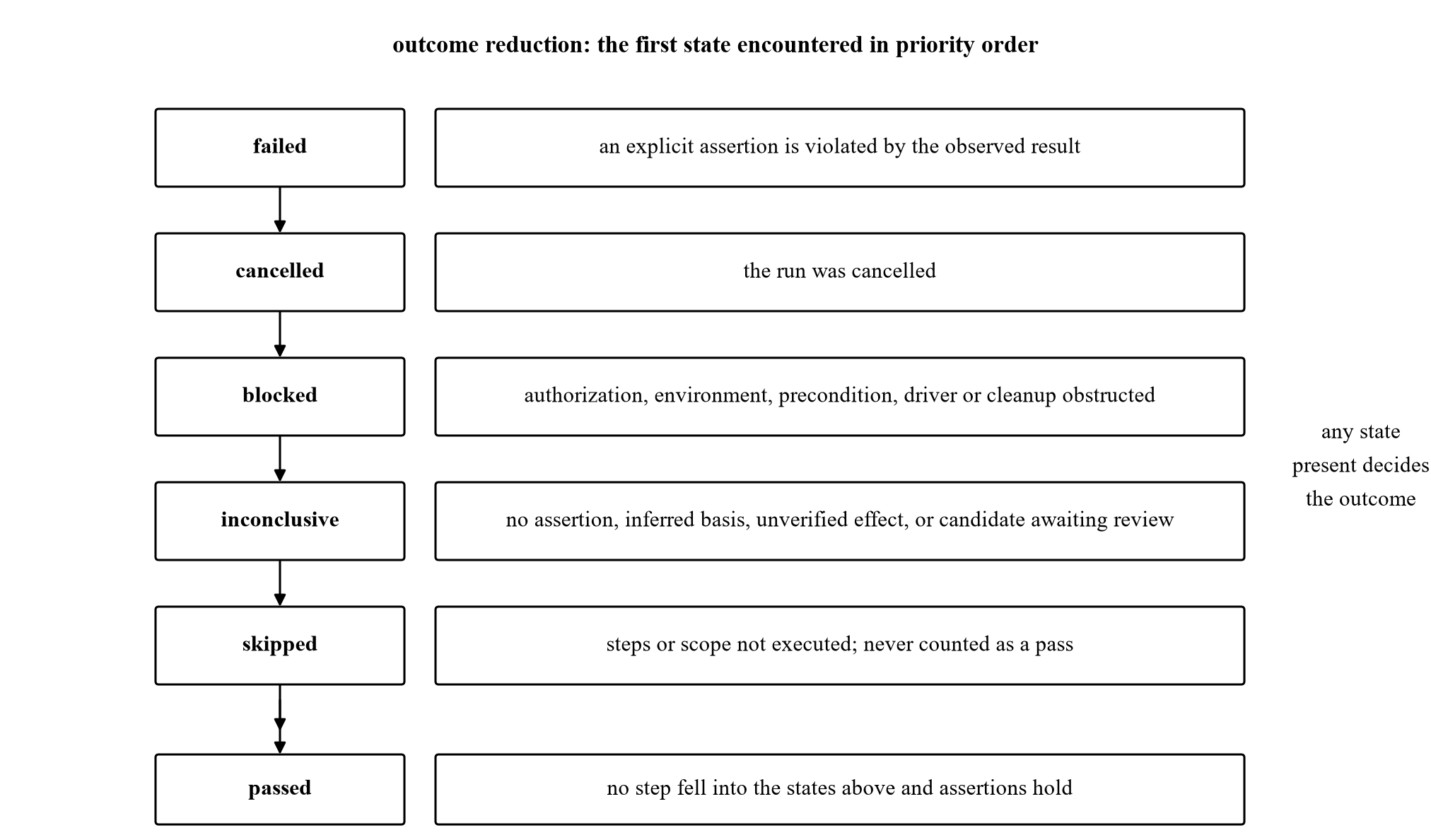}
\caption{Priority relation of the six-state outcome reduction.}
\end{figure}

Three corrections follow the reduction. If a policy obstruction occurred inside the case while the outcome is a pass, the outcome becomes blocked. If a page script exception occurred while the outcome is a pass, the outcome becomes inconclusive. If either the browser closed flag or the temporary profile removal flag is false, a passing outcome becomes blocked while a failing outcome remains failed. Cleanup that did not complete therefore always reaches the final outcome. Table 1 summarises the six states.

\begin{table}[H]
\centering
\caption{Outcome states, their meaning, and their typical trigger.}
\begin{tabular}{>{\raggedright\arraybackslash}p{3.00cm}>{\raggedright\arraybackslash}p{6.50cm}>{\raggedright\arraybackslash}p{5.90cm}}
\toprule
\textbf{Outcome} & \textbf{Meaning} & \textbf{Typical trigger} \\
\midrule
passed & Every declared assertion holds, the basis is confirmed, and no action is unverified & terminal state observed with a confirmed basis \\
failed & An observed result violates an explicit assertion & declared failure state or mismatched value \\
blocked & Authorization, environment, precondition, driver capability, or cleanup obstructed the observation & policy block, missing credential, unsupported surface, cleanup failure \\
inconclusive & No assertion, inferred basis, unverified effect, or candidate awaiting review & window expired, baseline already held, candidate finding \\
skipped & Steps or scope that were not executed & budget exhausted before execution \\
cancelled & The run was cancelled & cancellation requested by the caller \\
\bottomrule
\end{tabular}
\end{table}

Evidence is redacted before it is written. Fields whose key matches a sensitive pattern have their value replaced, query parameters with a sensitive key have their value replaced, credentials embedded in an address have their password replaced, and literal secrets supplied through environment variables are replaced as a whole. A page snapshot never reads input values or editable content, an address keeps only its origin and path, and network evidence keeps only the identifier, method, address, instant, status, and block flag. Files are written through an exclusively created temporary file that is synchronized and then atomically renamed, so a partial file cannot appear. Reading evidence resolves the real path of the run directory and of the target file and refuses to deliver anything outside the run directory or reached through a symbolic link, and a single artifact is bounded by sixteen mebibytes. The rendered report escapes all text and sets a content security policy, so that opening it loads no external resource and executes no embedded script. Deleting a run directory requires the condition given by Eq. (19).

\begin{equation}
\text{Del} (R)=I[\text{confirm} ]\cdot I[\text{state} (R)\in E]\cdot I[\text{marker} (R)=\text{tool} :\text{id} (R)]
\end{equation}

where Del($R$) is the deletion indicator of run $R$, confirm is the explicit confirmation given by the caller, state($R$) is the run state, $E$ is the set of states in which deletion is permitted, namely completed and cancelled, marker($R$) is the content of the ownership marker file inside the run directory, and tool:id($R$) is the ownership string formed by the tool name and the run identifier. Only a run directory that carries the ownership marker of this tool is ever removed, and a run that is still active is never removed.

A visual baseline comparison is performed only when the user has confirmed and placed a baseline image; the system never generates and accepts a baseline on its own. Before comparison, the file size, signature, header, dimension limit, and chunk structure of both images are validated, duplicate metadata chunks and illegal palette or transparency chunks are refused, and an interlaced image is checked against its decoded size, so that a crafted image cannot amplify the decoding cost. The pixel difference ratio is given by Eq. (20).

\begin{equation}
d=\frac{1}{N}\sum_{i=1}^{N} I[\text{max} _{c}| P_{i}^{c}-Q_{i}^{c}| >\theta ]
\end{equation}

where $d$ is the pixel difference ratio, $N$ is the number of pixels, $i$ is the pixel index, $c$ is the channel index, $P$\textsubscript{i}\textsuperscript{c} and $Q$\textsubscript{i}\textsuperscript{c} are the values of the actual screenshot and of the baseline image at pixel $i$ and channel $c$, and $\theta$ is the per-channel tolerance, which is twelve in this implementation. A dimension mismatch or a ratio above the declared limit yields an inconclusive step and a difference image for human review; the difference image path may not overwrite the baseline file.

Every observation in the method is bounded. Table 2 lists the budgets that bound a single scan, a single response, a single layout pass, and a single delivery, together with the effect of exceeding them. A budget is never silently extended: exceeding it either refuses the operation or marks the observation as incomplete, and in both cases the corresponding conclusion is weakened rather than strengthened.

\begin{table}[H]
\centering
\caption{Observation budgets and the effect of exceeding them.}
\begin{tabular}{>{\raggedright\arraybackslash}p{6.00cm}>{\raggedright\arraybackslash}p{2.50cm}>{\raggedright\arraybackslash}p{6.90cm}}
\toprule
\textbf{Budget} & \textbf{Value} & \textbf{Effect when exceeded} \\
\midrule
Feedback elements per scan & 50 & observation limited, step blocked \\
Text nodes per feedback scan & 2000 & observation limited, step blocked \\
Characters per feedback element & 2000 & observation limited, step blocked \\
Duration of one feedback scan & 50 ms & observation limited, step blocked \\
Rejection response body & 64 KiB & rejection undecidable, step blocked \\
Interface response body & 1 MiB & request refused \\
Elements scanned for layout & 15000 & layout marked incomplete \\
Controls recorded & 300 & layout marked incomplete \\
Text fragments compared & 1200 & layout marked incomplete \\
Fragment comparisons & 100000 & layout marked incomplete \\
Duration of a layout scan & 600 ms & layout marked incomplete \\
Artifact delivery & 16 MiB & delivery refused \\
\bottomrule
\end{tabular}
\end{table}

\section{Evaluation}
\subsection{Case study}
We illustrate the method on the negative scenario that motivates it. A controlled fixture contains exactly one key pair. A form is filled with the name of that existing key pair, and the step declares that the submission must be rejected, that the response must carry the business code that signals a duplicate name, that a visible error message must appear, and that the number of rows in the list must remain one. The step is authorized before dispatch, because the potential write request is a real write; the invariant is verified before the click; and the feedback observer records a baseline in which no matching message exists. After the click, the module attributes exactly one request whose origin, path, and method match the declaration, reads the response status and the business value in memory, and observes that the number of matching feedback elements increased. The matrix therefore yields a pass, and the report records the constraint kind, the rejection mode, the number of matched requests, the status, the feedback state, and the invariance state.

The same declaration produces four different outcomes under four different realities, and the distinctions are exactly those the matrix encodes. If the server rejects the submission but the interface shows no message, the step fails and the report names the missing feedback. If the interface shows a message that was already present before the click, the step is inconclusive, because nothing proves that the current action produced it. If a faulty client-side check lets the submission through and the server accepts it, the step fails on the rejection criterion. If the harness blocks the request, the step is blocked and the report states that the product outcome cannot be determined.

\subsection{Implementation and regression evidence}
The method is implemented as a background testing service that speaks the tool protocol over standard input and output and exposes the same capabilities through a command line interface. The implementation is validated by a regression suite of 101 cases that run against local mock sites; all 101 cases pass, and the suite completes in about five minutes on a desktop machine. The suite covers browser interaction, negative constraints, error feedback, layout geometry, scope interception at both layers, cancellation and cleanup, the tool protocol, report injection defence, and image comparison. Individual cases assert the properties that the method depends on: the egress proxy never contacts a disallowed destination, redaction removes sensitive keys and embedded credentials while preserving structural fields, the report refuses artifacts that escape through a directory symlink, and the image comparison blocks malformed files, oversized headers, inflate bombs, and duplicate metadata before writing anything.

A passing regression suite is evidence about the implementation, not about a business system. The suite does not access or validate any business server, and the implementation states that a passing self-check does not demonstrate that a real product is covered. The suite is therefore reported here as a check that the decision rules behave as formalized, not as a measurement of defect detection.

\subsection{Failure modes excluded by the criteria}
Table 3 lists the failure modes that the criteria exclude and the outcome that a conventional harness produces for the same situation. The list is derived from the decision rules rather than from measurements, and each row can be checked against a single equation: the causal rule of Eq. (10), the pass gate of Eq. (11), the window decision of Eq. (12), the freshness rule of Eq. (13), the attribution rule of Eq. (14), the invariance rule of Eq. (15), the matrix of Eq. (16), and the reduction of Eq. (18).

\begin{table}[H]
\centering
\caption{Failure modes and the outcome each criterion produces.}
\begin{tabular}{>{\raggedright\arraybackslash}p{6.00cm}>{\raggedright\arraybackslash}p{3.20cm}>{\raggedright\arraybackslash}p{6.20cm}}
\toprule
\textbf{Failure mode} & \textbf{Conventional outcome} & \textbf{Outcome under the method} \\
\midrule
Expected condition already held before the action & pass & unverified action, inconclusive \\
Action without a declared expectation & pass & unverified action, inconclusive \\
Observation window expired & fail & declared timeout outcome, inconclusive by default \\
Policy blocked a request during the step & fail & blocked \\
Stale error message mistaken for new feedback & pass & inconclusive, preexisting feedback \\
Server rejected but no visible feedback & pass & failed, missing feedback \\
Faulty client check submitted and server accepted & pass & failed, rejection not established \\
Several matching requests cannot be attributed & pass & inconclusive, ambiguous rejection \\
Cleanup of browser or profile not completed & pass & blocked \\
Candidate geometry finding reported as defect & fail & inconclusive, candidate awaiting review \\
\bottomrule
\end{tabular}
\end{table}

\subsection{Comparison with existing practice}
Table 4 compares the method with three common configurations: a driver framework, a vision model judging screenshots, and an interface-only check. The comparison is qualitative and concerns properties of the procedure rather than measured performance.

\begin{table}[H]
\centering
\caption{Qualitative comparison of testing configurations.}
\begin{tabular}{>{\raggedright\arraybackslash}p{4.20cm}>{\raggedright\arraybackslash}p{2.60cm}>{\raggedright\arraybackslash}p{2.60cm}>{\raggedright\arraybackslash}p{2.60cm}>{\raggedright\arraybackslash}p{3.40cm}}
\toprule
\textbf{Property} & \textbf{Driver framework} & \textbf{Vision model} & \textbf{Interface only} & \textbf{This method} \\
\midrule
Per-request authorization & global flag & not applicable & not applicable & per request, two layers \\
Causal verification of an action & no & no & no & yes \\
Joint verification of a negative constraint & partial & no & partial & yes \\
Timeout distinguished from failure & no & no & no & yes \\
Policy obstruction distinguished from defect & no & no & not applicable & yes \\
Declared layout rules with breakpoints & no & heuristic & not applicable & yes \\
Evidence confined to the run directory & no & no & not applicable & yes \\
Cleanup verified in the final outcome & no & no & no & yes \\
\bottomrule
\end{tabular}
\end{table}

\subsection{Threats to validity}
The evaluation is analytical. The failure modes follow from the decision rules, and the comparison concerns properties of the procedure rather than measured performance, so the conclusions do not depend on a particular site or run. Construct validity is limited because the strength of an outcome is defined by the criteria themselves; a reader who rejects the principle that an unobserved state is not a failure will also reject the default timeout outcome. Internal validity is limited by the coverage of the declared plan: a report describes what was planned and observed, never the whole product. External validity is limited by the supported surfaces: frames, workers, closed shadow trees, canvas surfaces, native dialogs, and socket-based business flows are outside the guaranteed scope. Execution time was not measured, because the cost of a run is dominated by the system under test and by the declared budgets.

\section{Discussion and Limitations}
The principle that a conclusion must not exceed its evidence has an obvious cost: fewer steps pass. A harness that converts every completed action into a pass produces a higher pass rate and a weaker report. The method deliberately accepts the first cost to avoid the second, and it makes the trade explicit by separating unverified actions from verified assertions rather than by silently lowering the bar.

Several limitations deserve emphasis. First, the method does not supply business semantics: it cannot decide whether a name should be unique, and a constraint that the user has not confirmed remains inferred, which caps the outcome at inconclusive. Second, an invariance check verifies declared page conditions only and never proves that a database was not mutated, so a negative test that passed still requires an agreed recovery plan for accidental writes. Third, feedback freshness is determined by comparing element counts across rendered frames, which can miss a message that flashes between two samples and cannot read native validation bubbles, frames, or closed shadow trees. Fourth, geometric candidates are heuristics over boxes rather than a pixel-level validation of what was painted, so a legal overlap and an illegal one are separated only by a declared rule and by human review. Fifth, the gate constrains what a well-behaved browser does; it is not a sandbox against a malicious browser or against other processes on the host.

The method also assumes that the caller can express expectations declaratively: a plan whose steps are operations rather than assertions can never yield a pass. This makes an unstated expectation visible, but it shifts work from the harness to the caller.

\section{Conclusion}
We presented a testing method in which every conclusion is derived from a bounded observation and is never stronger than the evidence collected inside it. The method combines an isolated session over a loopback channel, a two-layer request-level authorization gate, causal verification of actions, a joint verification matrix for negative constraints, and a six-state outcome reduction with a fixed priority. The decision criteria were formalized as twenty equations, and the failure modes that each criterion excludes were analysed. The resulting reports state what was asserted, what was observed, within which window, and with which evidence, which makes them auditable step by step. Future work includes extending the supported surfaces to frames and shadow trees, replacing element-count freshness with a finer notion of feedback identity, and studying how agents behave when their plans are constrained to produce verifiable assertions.

\end{document}